\documentclass[amsmath,twocolumn,showpacs,aps,prb]{revtex4-2}
\usepackage{bm}
\usepackage{graphicx}
\usepackage{subfigure}
\newcommand{\bq}{\begin{equation}}
\newcommand{\ee}{\end{equation}}
\begin{document}

\title{Field-induced coupling of flexural phonons and plasmons in two-dimensional crystals}

\author{E. G. Mishchenko}
\affiliation{Department of Physics and Astronomy, University of Utah, Salt Lake City, UT 84112, USA}
\affiliation{Lowenstein Sandler LLP, Centerville, UT 84014, USA}

\begin{abstract}
We study the collective dynamics of flexural phonons and plasmons in a suspended two-dimensional conductor subject to a perpendicular electric field. The field couples out-of-plane deformation to electron-density oscillations and modifies both collective modes. We derive a dispersion equation in terms of the polarization operator and apply it to graphene with carriers supplied by doping or thermal excitation, as well as to intrinsic graphene at zero temperature. The plasmon frequency increases with the applied field, while the flexural phonon softens and becomes unstable below a field-dependent threshold. As the wave vector increases, the phonon mode becomes stable and weakly attenuated. The effects of a net equilibrium charge, electron-induced attenuation, gate separation, and tension are also examined. Estimates for graphene indicate instability wavelengths accessible in suspended samples under experimentally attainable electric fields.
\end{abstract}

 \maketitle

\section{Introduction}

Exfoliated two-dimensional materials can have a thickness
of one or a few atomic layers and can be suspended to
reduce coupling to substrates and other structures.
This enables investigation of such systems in a more
isolated form. Graphene is an example of such a material
\cite{Novoselov2004,CastroNeto2009}; suspended graphene
has exhibited exceptionally high electron mobility
\cite{Bolotin2008}. Other examples include the
semiconductors molybdenum disulfide (MoS$_2$) and
molybdenum diselenide (MoSe$_2$), as well as the metallic
conductor niobium diselenide (NbSe$_2$)
\cite{Novoselov2005,Tongay2012}.
  Two-dimensional materials can be used in electronics, as chemical sensors, and in other applications.

Two-dimensional conducting systems with a nonzero density of carriers support propagation of plasma waves, or plasmons, in which oscillations of the electron density are accompanied by time-dependent electric fields.  For an isolated two-dimensional conductor with long-range Coulomb interactions, the long-wavelength plasmon spectrum has a square-root dependence, $\omega(k)\propto\sqrt{k}$, on the wave
vector \cite{Stern1967,Hwang2007}.  Its specific properties, including its attenuation, depend on the electronic spectrum of the underlying material.  In graphene, the plasmon frequency and screening reflect the Dirac spectrum \cite{Hwang2007}; at charge neutrality, thermally excited carriers can also support plasmons \cite{DasSarmaLi2013}.

Suspended two-dimensional systems also support propagation of acoustic phonons, including longitudinal and transverse in-plane modes with linear spectra, $\omega\propto k$.  Unlike a three-dimensional crystal, which has two transverse acoustic modes, an unstrained suspended two-dimensional system has one in-plane transverse acoustic mode, whereas its out-of-plane transverse, or flexural, mode has a quadratic dispersion,
\begin{equation}
  \omega_{\rm ph}(k)=k^2\sqrt{D/\rho},
\end{equation}
where $D$ is the flexural rigidity and $\rho$ is the areal mass density \cite{MounetMarzari2005,Mariani2008}.  This form of the spectrum follows from the bending force, which contains four spatial derivatives of the flexural displacement, rather than the two derivatives associated with the usual acoustic modes.  Tension and other effects can modify the long-wavelength behavior.  In a flat sheet with reflection symmetry, flexural motion and charge oscillations do not couple linearly.  As considered in this paper, an applied perpendicular electric field permits such coupling: a flexural deformation shifts the surface on which the electric-field boundary conditions are satisfied, allowing the deformation to interact with the electron density.

Reflection symmetry of an ideal flat graphene sheet restricts the coupling of its electrons to flexural motion.  In the absence of a symmetry-breaking field, the leading electron--flexural-phonon interaction involves pairs of flexural phonons \cite{Mariani2008}.  A perpendicular electric field breaks this symmetry and permits coupling linear in the displacement.  Gunst, Kaasbjerg, and Brandbyge examined the resulting one-phonon scattering and its effect on carrier mobility \cite{Gunst2017}.  Sohier, Calandra, and Mauri studied the same general class of gate-induced electron--flexural-phonon interactions using density-functional perturbation theory, emphasizing the role of electronic screening \cite{Sohier2017}.

\begin{figure}[h]
\resizebox{.45\textwidth}{!}{\includegraphics{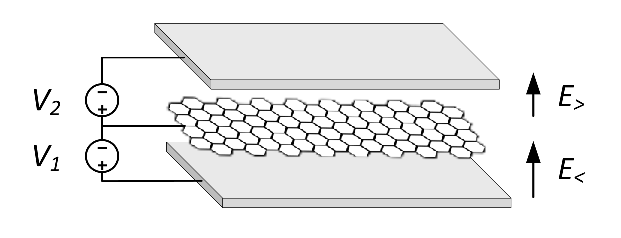}}
\caption{A two-dimensional system biased by top and bottom gates that control electric fields above and below the system and the density of electrons within it.}
\label{figure: exfoliated}
\end{figure}

The field also couples flexural deformation to collective charge dynamics.  When a sheet in a perpendicular field is tilted locally, the field acquires a component along the sheet and drives charge redistribution; the resulting charge oscillation experiences a normal force in the applied field.  Eriksson and Gorelik analyzed this feedback for a suspended graphene ribbon driven by an alternating perpendicular field and showed how plasmonic charge dynamics can selectively excite its mechanical modes \cite{Eriksson2015}.  Field-induced coupling between electrical response and out-of-plane motion of graphene has also been considered in the context of near-field heat transfer \cite{Volokitin2020}.

Related electromechanical instabilities have been studied in other
systems. Shikin and Williams analyzed the coupled plasmon--ripplon
modes of electrons on a liquid surface and identified two contributions
to the electrostatic softening of the surface waves: one arising from
deformation of the equilibrium surface charge and the other from
field-induced charge redistribution \cite{Shikin1981}. They also studied
the effects of electronic damping and a perpendicular magnetic field.
Kim and Sung considered the effects of excess charge and charge
fluctuations on the stability of a flexible membrane
\cite{KimSung2002}. In a different setting, Ambj\"ornsson, Lomholt, and
Hansen found that an applied potential can generate a destabilizing
contribution linear in wave number for a nonconducting membrane
separating media with different dielectric properties
\cite{Ambjornsson2007}.

In this paper, we consider the equilibrium collective modes of a suspended two-dimensional conductor subjected to a static perpendicular electric field.  We derive coupled equations for flexural displacement and electron-density oscillations, expressing the electronic response through the polarization operator.  We then apply the resulting dispersion equation to graphene in doped, thermally populated, and intrinsic regimes.  The field modifies the plasmon and flexural branches and can soften the flexural mode.  In the unstrained system with sufficiently distant gates, an instability of the phonon spectrum extends below a characteristic wave number
\begin{equation}
\label{threshold}
  k^*\sim\left({E_0^2}/{D}\right)^{1/3},
\end{equation}
where $E_0$ is the external field applied to the system.

The setup considered is illustrated in Fig.~\ref{figure: exfoliated}: a suspended two-dimensional system is positioned between two gates biased with voltages $V_1$ and $V_2$. By controlling these voltages, the electric fields  $E_>$ above and  $E_<$ below the system can be independently changed, including both the magnitudes and directions. Additionally, at least in zero-gap (or low-gap) materials such as graphene, these fields allow control of the electron density in the system by driving it away from its neutrality point. As such, the average charge density in the system can be controlled with the difference of the fields, $4\pi \overline{\sigma} =E_>-E_<$, causing the system to be selectively electron-doped ($\overline{\sigma}<0$) or hole-doped ($\overline{\sigma}>0$).

The plan of the paper is as follows. In Section II
we derive and solve a system of coupled equations describing coupling of electron density to deformation of a suspended system facilitated by electrostatic potential to obtain a dispersion equation characterizing plasmon oscillations of electron density together with flexural phonon deformation.
 In Section III we solve the obtained dispersion equation for various situations of intrinsic and extrinsic graphene. Section IV discusses typical values that can be realized in experiments. Section V presents a
discussion of the results.

\section{Geometric coupling of flexural deformation and electron density}

The Hamiltonian of the system illustrated in Fig.~\ref{figure: exfoliated} consists of several terms,
\bq
\label{flexural Hamiltonian}
H=H_{ph} +H_{e} +H_{f} + H_{int}.
\ee
The first contribution in Eq.~(\ref{flexural Hamiltonian}) is the long-wavelength phonon Hamiltonian \cite{MounetMarzari2005,Mariani2008}, 
\bq
\label{phonon Hamiltonian}
H_{ph}=\frac{1}{2}\int d^2 r_\parallel \Bigr[ \rho\dot h^2+{D}(\nabla^2_\parallel h)^2\Bigr],
\ee
where $h=h(x,y)$ is the flexural deformation of the system and $\rho$ and $D$ denote its two-dimensional mass density and flexural rigidity constant, respectively. The Hamiltonian (\ref{phonon Hamiltonian}) describes an unstrained system. In the presence of strain, an additional term $\propto (\nabla_\parallel h)^2$ should be added to $H_{ph}$. Below, we first consider an unstrained system, in which flexural phonons have the spectrum $\omega_{ph}(k)=k^2 \sqrt{{D}/{\rho}}$.
 
 The second term in Eq.~(\ref{flexural Hamiltonian}) is the electron Hamiltonian. In the example of graphene, this Hamiltonian is at low energies of the Dirac type \cite{CastroNeto2009},
\bq
\label{electron Hamiltonian}
H_{e}=-iv  \int d^2 r_\parallel \psi^\dagger {\bm \sigma}_\parallel \cdot \nabla_\parallel \psi.
\ee
Here $\psi$ and $\psi^\dagger$ are electron operators, $v$ is the electron velocity, and ${\bm \sigma}_\parallel = (\sigma_x, \pm \sigma_y)$ are pseudospin Pauli operators, with different signs (chiralities) corresponding to different Dirac points in the Brillouin zone. (Throughout the paper, we assume that $\hbar =k_B=1$.)

 The third term in Eq.~(\ref{flexural Hamiltonian}) is the Hamiltonian of the electric field
\bq
\label{field Hamiltonian}
H_{f}=\frac{1}{8\pi} \int d^2 r \, dz (\nabla \varphi)^2,
\ee
described by its electrostatic potential $\varphi$. Note that the integral here is extended over the three-dimensional space where the electric field exists, unlike other terms in the Hamiltonian  taken over the two-dimensional space of the system.

\begin{figure}[h]
\resizebox{.35\textwidth}{!}{\includegraphics{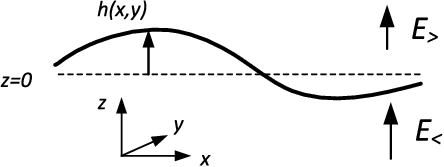}}
\caption{Flexural deformation $h({\bf r}_\parallel)$ of a suspended two-dimensional system subject to vertical electric field. The fields $E_>$ and $E_<$ are different if the system carries net charge.}
\label{figure: flexural}
\end{figure}

 The last term in Eq.~(\ref{flexural Hamiltonian}) is the Hamiltonian of interaction of electrons with the electric field,
\bq
\label{electron-field Hamiltonian}
H_{int}=\int d^2 r_\parallel [\overline{\sigma} -e \delta n ({\bf r}_\parallel)]\, \varphi ({\bf r}_\parallel, h({\bf r}_\parallel)),
\ee
 where $-e$ is the electron charge and the potential $\varphi$ is taken at the actual position of the electrons determined by the deformation of the system, see Fig.~\ref{figure: flexural}.
The equilibrium charge density $\overline \sigma$ is determined by the excess (or deficit) of average electron density over the density of positive ions; the value $\delta n ({\bf r}_\parallel)$ is the oscillating part of the electron particle density.

The potential $\varphi ({\bf r}_\parallel, z)$ obeys Poisson's equation:
\begin{align}
\label{Poisson}
\frac{\partial^2 \varphi} {\partial z^2} + \nabla_\parallel^2 \varphi = 4\pi \, [e \delta n ({\bf r}_\parallel)-\overline \sigma ]\, \delta(z-h({\bf r}_\parallel)).
\end{align}
According to this equation, the potential at the surface of the system is continuous,
\begin{align}
\label{first equation}
\varphi_>({\bf r}_\parallel,z=h({\bf r}_\parallel,t)) = \varphi_< ({\bf r}_\parallel, z=h({\bf r}_\parallel,t)),
\end{align}
which ensures the continuity of the tangential component of the electric field across the surface. The notations $>$ and $<$ correspond to the regions of space above and below the system, respectively.

We now perform the expansion of all equations to the linear order in the oscillating electron density $\delta n$, displacement $h$, and potential $\delta \varphi$. For the boundary condition (\ref{first equation}), this expansion reads
\begin{align}
\label{first boundary}
\delta\varphi_> ({\bf r}_\parallel,0) -h ({\bf r}_\parallel) {E}_{>} =\delta\varphi_<({\bf r}_\parallel,0) -h ({\bf r}_\parallel) E_{<}.
\end{align}
To the linear order, it is sufficient to replace $\partial \varphi_>/\partial z$ (and similarly $\partial \varphi_</\partial z$) with the equilibrium value $-E_>$ (and $-E_<$).
Note that since
\begin{align}
\label{fields above and below}
{E}_{>} =E_0+2\pi \overline{\sigma}, \hspace{0.4cm} E_{<} =E_0-2\pi \overline{\sigma},
\end{align}
the first boundary condition (\ref{first boundary}) becomes,
\begin{align}
\label{second equation}
\delta\varphi_> ({\bf r}_\parallel,0) - \delta\varphi_< ({\bf r}_\parallel,0) = 4\pi h({\bf r}_\parallel) \overline{\sigma}.
\end{align}

We next consider plane wave propagation in which all oscillating quantities depend on the in-plane coordinates and time $\propto \exp{(i{\bf k}\cdot {\bf r}_\parallel-i\omega t})$. Since anywhere but right on the surface of the system, the potentials $\delta \varphi_{>}$ and $\delta \varphi_{<}$ satisfy Laplace's equation, their solutions decaying with $|z|$ are then
$\delta \varphi_{>} \propto e^{-kz}$ and  $\delta \varphi_{<} \propto e^{kz}$, where $k=|{\bf k}|$ is the absolute value of the wave vector.

Integrating now Poisson's equation (\ref{Poisson}) across an infinitesimal vicinity of $z=0$, we obtain the second boundary condition for amplitudes of the potentials, 
\begin{align}
\label{second boundary}
\delta\varphi_> +\delta\varphi_< =-\frac{4\pi e }{k}\delta n.
\end{align}
 The first boundary condition (\ref{first boundary}), being local, retains its form in the Fourier space. It now follows from Eqs.~(\ref{first boundary}) and (\ref{second boundary}) that
\begin{align}
&\delta\varphi_{>} = 2\pi \left(\overline{\sigma} h -e \frac{\delta n}{k} \right), \nonumber\\
&\delta\varphi_{<} = -2\pi \left(\overline{\sigma} h +e \frac{\delta n}{k} \right).
\end{align}
This means that the potential  acting on the electrons in the system is 
\bq
\delta \varphi = \delta\varphi_> -h E_{>} (0)=-E_0 h -\frac{2\pi e}{k}\delta n.
\ee 
The first term in this expression accounts for the force on the electrons caused by the component of the external field $E_0$ along the direction of the surface tilted by its displacement.

In the linear response formalism \cite{Mahan2000}, the induced variation of the electron density is proportional to the potential acting on electrons, for a Fourier harmonic with given ${k}$ and $\omega$,
\begin{align}
\label{pol_operator}
\delta n  =-e \Pi (k,\omega) \delta \varphi,
\end{align}
where $\Pi (k,\omega)$ is the system's polarization operator (the retarded density-density correlation function), which depends on its specific Hamiltonian $H_e$.

As a result, the relation between electron density and elastic displacement is 
\begin{align}
\label{pol_operator2}
\left[1-V(k)\Pi (k,\omega)\right] \delta n =eE_0 \Pi (k,\omega) h,
\end{align}
where $V(k)=2\pi e^2/k$ is the two-dimensional Coulomb interaction.

The equation of motion for the flexural displacement $h ({\bf r}_\parallel,t)$ includes the force experienced by the electrons:
\begin{align}
\label{lattice equation}
 \rho\frac{\partial^2 h}{\partial t^2} +D\nabla^4 h = [\overline{\sigma} -e \delta n ({\bf r}_\parallel)] E_z ({\bf r}_\parallel,h({\bf r}_\parallel,t)),
\end{align}
where $E_z= E_0-{\partial \delta \varphi}/{\partial z}$ is the electric field (excluding self-action). 

In the Fourier representation, the linearized elastic equation (\ref{lattice equation}) becomes,
\begin{align}
\label{lattice equation1}
 \left(-\rho\omega^2 +Dk^4 \right)  h = \overline{\sigma}  \delta E_z - eE_0 \delta n ,
\end{align}
where $\delta E_z$ is the electric field experienced by the electrons. This field excludes self-action and according to the usual electrostatic result is the half-sum of the electric fields above and below the system:
\bq
\delta E_z = \frac{1}{2} \left( k \delta\varphi_> -k \delta \varphi_<\right) =2 \pi \overline{\sigma}k h.
\ee
Equation (\ref{lattice equation1}) becomes,
\begin{align}
\label{lattice equation2}
 \left(-\rho\omega^2 +Dk^4 - 2\pi \overline{\sigma}^2 k \right)  h = - eE_0 \delta n.
\end{align}

The compatibility condition of Eqs.~(\ref{pol_operator2}) and (\ref{lattice equation2}) gives the wave dispersion equation,
\begin{align}
\label{dispersion equation}
 \rho\omega^2 -Dk^4 +2\pi\overline{\sigma}^2 k -\frac{e^2E_0^2 \Pi (k,\omega)}{1-V(k)\Pi (k,\omega)} = 0,
\end{align}
which describes the coupled dynamics of plasmons and flexural phonons in the presence of external electric field and/or equilibrium net charge density. 

The above derivation of Eq.~(\ref{dispersion equation}) presumed that the distance from the gates (see Fig.~\ref{figure: exfoliated}) to the two-dimensional system is much greater than $1/k$. It is straightforward to generalize the derivation to the situation where ideal conducting gates are located at distances $d_>$ and $d_<$ above and below, respectively, where the fluctuating potential $\delta \varphi$ vanishes. As a result, the same Eq.~(\ref{dispersion equation}) applies with the potential that is \cite{gates}
\begin{align}
\label{Coulomb screened}
V(k) =\frac{4\pi e^2 }{k}\frac{\tanh(kd_>)\tanh(kd_<)}{\tanh(kd_>)+\tanh(kd_<)}.
\end{align} 
When the wave vector $k$ is larger than the inverse screening distance $1/d$, the Coulomb interaction (\ref{Coulomb screened}) is unscreened. As the wave vector gets smaller, the Coulomb interaction becomes constant $V(0)= 4\pi e^2 d$, where $d=d_>d_</(d_>+d_<)$.

\section{Field-modified dispersion of phonons and plasmons}

The derived equation (\ref{dispersion equation}) generally applies to an arbitrary suspended two-dimensional system whose properties enter via the mass density, flexural rigidity, and polarization operator that captures details of the electron response to a scalar field. In this section, we illustrate the solution of this equation using an example of intrinsic (undoped) and extrinsic (doped) monolayer graphene. 

\subsection{Chemically or temperature-doped neutral graphene}

We first consider a situation of graphene having a non-zero density of charge carriers in equilibrium, caused by a nonzero chemical potential $\mu$ or temperature $T$. On the other hand, we assume that the system has no net charge, $\overline{\sigma}=0$. In particular, if the carriers are supplied by chemical dopants, the negative charge of the added electrons is compensated by the corresponding positive charge of dopant nuclei (or vice versa, in case of hole doping). We also assume that the field-inducing gates, cf. Fig.~\ref{figure: exfoliated}, are located at sufficiently large distances, $k d_>, \, kd_< \gg 1$, such that $V(k)\approx 2\pi e^2/k$.   

In the dynamic range, $\text{max} (T,|\mu|) \gg \omega \gg kv$, the polarization operator is \cite{FalkovskyPershoguba2007,FalkovskyVarlamov2007}
\begin{align}
\label{polarization operator extrinsic}
\Pi(k,\omega)=  \frac{k^2}{\pi\omega^2} \mu_{\rm eff}, \hspace{0.4cm} \mu_{\rm eff} =2T \ln{\left(2\cosh{\frac{\mu}{2T}}\right)},
\end{align}
with the parameter $\mu_{\rm eff}$ being an energy scale determining the density of carriers.

At sufficiently low (see below) values of $k$, the elastic force $Dk^4$ can be neglected and the 
solution of the dispersion equation (\ref{dispersion equation}) has two branches:
\begin{align}
\label{plasmon solution}
\omega^2_\pm(k) = k e^2\mu_{\rm eff} \left(1 \pm \sqrt{1+\frac{E_0^2}{\pi e^2\rho \mu_{\rm eff} } } \right).
\end{align}

For small electric fields $E_0$, expanding to the lowest (second) order in it, we obtain for the upper-sign solution, 
\begin{align}
\label{plasmon solution_high}
\omega_+^2(k) = \left( 2 e^2 \mu_{\rm eff} +\frac{E_0^2}{2\pi \rho}\right)k,
\end{align}
and for the lower-sign solution,
\begin{align}
\label{plasmon solution_low}
\omega_-^2(k) = -\frac{E_0^2}{2\pi \rho} k.
\end{align}

The solution (\ref{plasmon solution_high}) corresponds to the usual two-dimensional plasmon whose frequency is modified (increased) by the electric field. The second solution (\ref{plasmon solution_low}) corresponds to two imaginary frequencies $\pm i|\omega_-(k)|$. The presence of the positive imaginary frequency indicates exponential growth of the corresponding solution with time, $e^{-i\omega_- t}=e^{|\omega_-|t}$. As a result, the long-wavelength spectrum of waves is unstable, the instability caused by the electric field $E_0$. 

The instability persists up to $k=k^*$ whose value can be determined as follows. Note that as the wave vector increases, the elastic term $Dk^4$ increases and eventually stabilizes the solution $\omega_-(k)$, which at large $k$ becomes the usual flexural phonon. The effect of the elastic term is to reverse the decrease of $\omega_-^2(k)$ and cause it to cross the axis $\omega=0$, at which point the lower solution becomes stable. Setting $\omega=0$ in Eq.~(\ref{dispersion equation}), we find the equation for the stability point $k^*$:
\begin{align}
\label{stability equation}
 Dk^{*4}+\frac{e^2E_0^2 \Pi (k^*,0)}{1-V(k^*)\Pi (k^*,0)} = 0.
\end{align}

Since the value $k^*$  in any case goes to zero with the electric field $E_0$, the value $V(k^*)|\Pi (k^*,0)| \gg 1$. Correspondingly, the polarization operator drops out from Eq.~(\ref{stability equation}), which yields,
\begin{equation}
k^* =\left(\frac{E_0^2}{2\pi D}\right)^{1/3}.
\end{equation}

At larger wave vectors $k \gg k^*$, the frequency $\omega_-(k)$ increases rather slowly, such that the electron response remains static, $\omega \ll kv$. Under most realistic  conditions, because $k$ remains much less than $\mu_{\rm eff}/v$, the value $V(k)|\Pi (k,\omega)| \approx V(k)|\Pi (k,0)|\gg 1$, and the solution of the dispersion equation (\ref{dispersion equation}) is
\begin{align}
\label{dispersion phonon}
 \omega_-^2(k) = \frac{D}{\rho} k^4 -\frac{E_0^2}{2\pi\rho}k.
\end{align}

Notably, Eq.~(\ref{dispersion phonon}) turns out to be a good approximation across the whole range of wave vectors, from $k\ll k^*$ to $k \gg k^*$. Indeed, unlike the high-frequency plasmon mode $\omega_+(k)$, for which $V(k)\Pi (k,\omega) \approx 1$, for the low-frequency mode $|\omega_-(k)| \ll \omega_+(k)$ and $V(k)|\Pi (k,\omega)| \gg 1$ throughout the whole range of wave vectors.

\begin{figure}[h]
\resizebox{.35\textwidth}{!}{\includegraphics{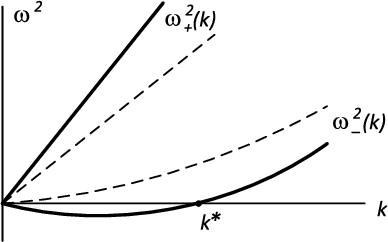}}
\caption{Illustration of the spectrum of plasmons, $\omega_+(k)$, and flexural phonons, $\omega_-(k)$, in suspended graphene for zero transverse electric field $E_0=0$ (dashed lines) and nonzero electric field $E_0 \ne 0$ (solid lines).}
\label{figure: spectrum}
\end{figure}

The spectrum of plasmon and flexural phonon modes is illustrated schematically in Fig.~\ref{figure: spectrum}.

Coupling to electron oscillations causes phonons to have a non-zero attenuation. From Eq.~(\ref{dispersion equation}), the  phonon spectrum, $\omega_-(k)-i\gamma$, acquires an imaginary part. In the phonon range, $\omega \ll kv \ll \mu_{\rm eff}$, the polarization operator is \cite{FalkovskyVarlamov2007,Wunsch2006}
\begin{align}
\label{polarization operator extrinsic static}
 \Pi(k,\omega)= -\frac{2 \mu_{\rm eff}}{\pi v^2} \left(1+i\frac{\omega}{kv}\right).
\end{align} 
Extracting the real and imaginary parts of the last term in Eq.~(\ref{dispersion equation}) to the lowest order in $1/\mu_{\rm eff}$, we obtain the dispersion equation in the form
\begin{align}
\omega^2+2i\gamma \omega -\omega^2_-(k)=0,
\end{align}
with $\omega_-(k)$ given by Eq.~(\ref{dispersion phonon}) and the attenuation parameter given by
\begin{align}
\label{attenuation highT}
\gamma = \frac{v E_0^2 k}{16\pi e^2 \rho \mu_{\rm eff}}.
\end{align}
Sufficiently far above the threshold $k=k^*$, the phonon spectrum is complex, $\omega_-(k)-i\gamma$, with small imaginary part. Since $\gamma$ remains non-zero even at the threshold, the phonon modes remain overdamped, $\omega_-(k) \lesssim \gamma$, within a narrow range $k-k^* \propto E_0^{10/3}$.

\subsection{Field-doped charged graphene}

When graphene is gate-doped such that the number of electrons is different from the number of holes, $\overline \sigma \ne 0$, the spectrum of phonons $\omega_-(k)$ is further modified. Since we still have $V(k) |\Pi (k, \omega)|\gg 1$ for the relevant frequencies and wave vectors, solution of Eq.~(\ref{dispersion equation}) is straightforward,
\begin{align}
\label{dispersion field-driven}
\omega_-^2(k) = \frac{D}{\rho} k^4 -\frac{k}{2\pi\rho} \left[E_0^2 +(2\pi \overline \sigma)^2 \right].
\end{align}
Note that $E_0^2 +(2\pi \overline \sigma)^2 = (E_>^2+E_<^2)/2$.

For the plasmon solution $\omega_+(k)$, the effect of $\overline \sigma$ is determined using again the observation that the elastic force $Dk^4$ can be neglected there. The correction is much smaller than for the phonon mode,
\begin{align}
\label{plasmon solution_high_with _sigma}
\omega_+^2(k) = \left( 2 e^2 \mu_{\rm eff} +\frac{E_0^2}{2\pi \rho}-\frac{E_0^2 \overline \sigma^2}{2 e^2\mu_{\rm eff}\rho^2 }\right)k.
\end{align}
Note that $E_0^2 \,\overline \sigma^2 = (E_>^2-E_<^2)^2/64\pi^2.$

\subsection{Uncharged intrinsic graphene}

Finally, in intrinsic graphene at zero temperature, $\mu_{\rm eff}=0$ and $T=0$, the plasmon mode $\omega_+(k)$ is absent. The polarization operator in this case is \cite{Gonzalez1999,Wunsch2006}
\begin{align}
\Pi(k,\omega)= -\frac{k^2}{4\sqrt{k^2v^2-\omega^2}}\approx -\frac{k}{4v},
\end{align}
where the last approximation is valid in the phonon range of frequencies, $kv \gg \omega$.  The solution of the dispersion equation (\ref{dispersion equation}) is now
\begin{align}
\label{dispersion intrinsic}
 \omega^2= \frac{D}{\rho} k^4 -\alpha \frac{E_0^2}{2\pi \rho}k,
\end{align}
where $\alpha = g/(1+g)$ is the effective strength of the Coulomb interaction, $g=\pi e^2 /2v$, in  graphene. Since $\alpha \sim 1$, the behavior of the phonon mode in the intrinsic graphene largely resembles that in uncharged extrinsic graphene, Eq.~(\ref{dispersion phonon}).

\subsection{Closely positioned gates}

The equations of this section hold provided the electric field-inducing gates are not too close, $k^* d_>, \, k^*d_< \gg 1$. 
If this is not the case, the interaction $V(k)$ has to be taken in the general form, Eq.~(\ref{Coulomb screened}). Noting that the static polarization operator in extrinsic graphene $\Pi (k,0) \sim -\mu_{\rm eff}/v^2$, estimating the strength of the interaction as $V(k) \simeq 2\pi e^2 \text{min} (1/k,d)$, and further noting that in graphene $e^2 \sim v$, we see that the condition $V(k)|\Pi (k,0)|\gg 1$ is still satisfied provided that 
\begin{align}
\mu_{\rm eff}/v \gg \text{max} (k^*, 1/d).
\end{align}
Under such conditions where the ``effective Fermi wavelength'' $v/\mu_{\rm eff}$ is shorter than both of the phonon wavelength and the screening distance, the phonon dispersion becomes
\begin{align}
\label{dispersion phonon1}
 \omega_-^2(k) = \frac{D}{\rho} k^4 -\frac{E_0^2}{4\pi\rho}k\left[\coth(kd_>)+\coth(kd_<) \right].
\end{align}

At low $k\, \text{min} (d_> \,d_<) \ll 1$ the second term in this expression becomes $k$-independent. For example, when both $k^* d_>, \, k^*d_< \ll 1$, the threshold is at
\begin{equation}
k^* =\left(\frac{E_0^2}{4\pi D d}\right)^{1/4}, \hspace{0.4cm} d=\frac{d_>d_<}{d_>+d_<}.
\end{equation}
Note the changed dependence of the instability threshold $k^*$ on the electric field $E_0$ compared with Eq.~(\ref{threshold}).

\subsection{The effect of strain}

The formalism developed above applies when the suspended system is subject to strain $\tau$. In this case, the phonon Hamiltonian (\ref{phonon Hamiltonian}) acquires an additional term $\tau (\nabla h)^2/2$. Accordingly, the term $-\tau k^2 $ has to be included \cite{Mariani2008} in the left-hand side of the dispersion equation (\ref{dispersion equation}), with the corresponding changes to the phonon dispersion (\ref{dispersion phonon}) and the threshold momentum (\ref{threshold}).

\section{Experimental estimates}

To estimate the characteristic scale of the instability, we use the
bending rigidity $D=1.1~\mathrm{eV}$ and the areal mass density
$\rho=7.6\times10^{-7}~\mathrm{kg/m^2}$ for graphene
\cite{Booth2008}. In the tensionless, strongly screened regime with
distant gates, an average perpendicular field
$E_0=0.08~\mathrm{V/nm}$ yields the threshold wave vector
$k^*\simeq 0.086~\mathrm{nm}^{-1}$, corresponding to the wavelength
$2\pi/k^*\simeq 73~\mathrm{nm}$. The frequency of the bare flexural
phonon at this wave vector is
$\omega_{\rm ph}(k^*)/2\pi\simeq 0.57~\mathrm{GHz}$, while the
field-modified frequency vanishes at the threshold. In the absence of
damping, the maximum growth rate occurs at
$k=k^*/4^{1/3}$, corresponding to a wavelength of approximately
$116~\mathrm{nm}$ and a growth time of approximately $0.41~\mathrm{ns}$.
Residual tension shifts the threshold to smaller wave vectors; for
example, a tension of $0.01~\mathrm{N/m}$ increases the threshold
wavelength to approximately $0.56~\mu\mathrm{m}$. The observation of the
instability will therefore depend on the tension and dimensions of the
suspended sheet, as well as on the attainable electric field.

\section{Summary}
We have considered the coupling between flexural
deformation and electron-density oscillations in a
suspended two-dimensional conductor subject to a
perpendicular electric field. By combining the elastic
equation of motion with the electrostatic boundary
conditions and the electronic polarization operator, we
obtained a dispersion equation for the coupled modes.
The formulation applies to a general two-dimensional
electron system; its electronic properties enter through
the polarization operator.

For graphene with a finite density of carriers, the
coupling increases the plasmon frequency and reduces the
frequency of the flexural mode. The latter becomes
unstable at sufficiently long wavelengths. As the wave
vector increases, the bending rigidity reverses the
decrease of the squared flexural-mode frequency and
restores stability above a threshold wave vector. In the
strong-screening regime with distant gates, the threshold
scales as $k^*\propto E_0^{2/3}$. Electron--hole
excitations also lead to attenuation of the stable
flexural mode.

We have also considered the effects of equilibrium
charge, finite gate separation, and tension. In
particular, bringing the gates closer changes the
wave-vector dependence of the electrostatic contribution
and can modify the field dependence of the instability
threshold. Tension opposes the instability and shifts
the threshold to longer wavelengths. For intrinsic
graphene at zero temperature, the plasmon is absent,
but the electronic polarization continues to modify
the flexural spectrum.

Using representative graphene parameters, we find that
a perpendicular field of $0.08\,\mathrm{V/nm}$ produces
a threshold wavelength of approximately $73\,\mathrm{nm}$
in the tensionless, strongly screened limit. Residual
tension can increase this wavelength substantially,
making the mechanical state and dimensions of the
suspended sheet important for observing the instability.


\begin{thebibliography}{99}
\bibitem{gates} If the system has a net charge $\overline{\sigma}\ne 0$, the third term in Eq.~(\ref{dispersion equation}) should also be replaced with
$$
2\pi \overline{\sigma}^2 k \to \frac{4\pi \overline{\sigma}^2k}{\tanh(kd_>)+\tanh(kd_<)},
$$
and $E_0$ in the fourth term replaced with
$$
E_0  \to E_0 + 2 \pi \overline{\sigma} \frac{\tanh(kd_<)-\tanh(kd_>)}{\tanh(kd_>)+\tanh(kd_<)}.
$$
\end{thebibliography}
\end{document}